\documentclass[runningheads]{llncs}
\usepackage[T1]{fontenc}
\usepackage{microtype}
\usepackage{graphicx}
\usepackage{booktabs}
\usepackage{array}
\usepackage{multirow}
\usepackage{amsmath}
\usepackage{marvosym}
\usepackage{xcolor}
\usepackage[hidelinks]{hyperref}
\usepackage{url}
\begin{document}
\title{Does Reinforcement-Learned Reasoning Make LLM Rerankers Generalise? A Reproducibility Study of Rank-R1}
\titlerunning{A Reproducibility Study of Rank-R1}
\author{Anpu Li\orcidID{0009-0008-6782-7113} \and
Wenlan Wei\textsuperscript{(\Letter)}\orcidID{0000-0003-2116-6168} \and
Wenhe Li\orcidID{0009-0007-7715-2036}}
\authorrunning{A. Li et al.}
\institute{Independent Researcher, United States\\
\email{anpu.li@nyu.edu}, \email{ww367@cornell.edu}, \email{wl1508@nyu.edu}}
\maketitle

\begin{abstract}
Rank-R1 trains Setwise LLM rerankers with Group Relative Policy Optimization (GRPO) so that they
reason before selecting the most relevant document. Its authors report that GRPO training matches
supervised fine-tuning (SFT) in-domain with a fraction of the training data, and that it
generalises better to reasoning-intensive retrieval, with a 14B model surpassing a GPT-4-based
listwise reranker on BRIGHT. We replicate these experiments with the released code and checkpoints
on a single 24\,GB consumer GPU, examine sources of variation that the original study does not
report (document order inside comparisons, code revisions, inference-server defaults, first-stage
settings), and test whether the conclusions carry over to two benchmarks released after the
original work: TEMPO (temporal reasoning) and RECOR (conversational reasoning). The GRPO--SFT
comparisons behind both claims reproduce: in-domain, the released checkpoints are within .03
nDCG@10 of each other, and on BRIGHT the 14B GRPO model improves on SFT by .040 (reported: .038),
although the original's own zero-shot results attribute only a third of this gap to RL training.
Which of the two leads in-domain at 7B changes with the shuffle seed and between the two published
versions of the paper; with 43 and 54 test queries, such differences remain unresolved even over
ten seeds. On the new benchmarks, GRPO shows no advantage over SFT on temporal queries or on
RECOR's new conversational domains; its advantage is confined to RECOR's BRIGHT-derived domains,
where the SFT model falls below BM25 and often falls back to the first-shown document.
\end{abstract}

\section{Introduction}
Large language models (LLMs) are now routinely used as second-stage rerankers. A recent line of
work trains them to produce an explicit reasoning trace before a relevance
decision~\cite{zhuang2025rankr1,zhang2025rearank,liu2025reasonrank,weller2025rank1}.
Rank-R1~\cite{zhuang2025rankr1} was among the first of these methods: it starts from the Setwise
prompting approach~\cite{zhuang2024setwise}, in which the LLM picks the most relevant of a small
set of documents and a heap sort assembles the top-$k$ ranking, and trains Qwen2.5-Instruct
models~\cite{qwen2025qwen25} with GRPO~\cite{shao2024deepseekmath}, rewarding only a correct,
well-formatted answer on MS~MARCO~\cite{bajaj2016msmarco}. The study makes two central claims:
\begin{itemize}
\item[\textbf{C1}] In-domain (TREC DL19/DL20~\cite{craswell2020dl19,craswell2021dl20}),
GRPO-trained Rank-R1 is on par with Setwise SFT trained on the full data, while using only 18\%
of it.
\item[\textbf{C2}] Out-of-domain, on the reasoning-intensive BRIGHT benchmark~\cite{su2025bright},
Rank-R1 outperforms both zero-shot and SFT Setwise rerankers, particularly at 14B, where it also
surpasses a GPT-4-based listwise reranker.
\end{itemize}
Both claims matter beyond this one method: whether RL-induced reasoning, rather than more or
better supervised data, is what makes rerankers robust to new kinds of information needs is a
central open question for reasoning rerankers~\cite{jedidi2025overthink}.

In the terminology of the ECIR call, which follows the original ACM definitions adopted by
SIGIR~\cite{ferro2018sigir}, RQ1--RQ2 below form a replicability study (a different team using the
original artefacts, here with a re-implemented client and a different inference stack) and RQ3 a
reproducibility study (new data); the current ACM policy~\cite{acm2020badging} swaps the two
terms. We ask:
\begin{itemize}
\item[\textbf{RQ1}] Can the DL19/DL20 and BRIGHT results be reproduced with the released code and
checkpoints on commodity hardware?
\item[\textbf{RQ2}] How sensitive are the conclusions to factors that the original study leaves
unreported: the random order of the documents inside each Setwise comparison, the code
revision, the inference stack, and the first-stage configuration?
\item[\textbf{RQ3}] Do the conclusions hold on reasoning-intensive benchmarks released after the
original study that stress different kinds of reasoning: temporal grounding
(TEMPO~\cite{abdallah2026tempo}) and multi-turn conversational context (RECOR~\cite{ali2026recor})?
\item[\textbf{RQ4}] What does the reasoning cost, in generated tokens and failure modes, relative to
the non-reasoning SFT reranker?
\end{itemize}
Our findings are as follows. With the released checkpoints on one RTX~4090, the GRPO--SFT
comparisons behind both claims reproduce: our DL results are as close to the published values as
the two versions of the original paper are to each other, and the BRIGHT gap between GRPO and SFT
is .040 (reported .038), although by the original's own zero-shot results only about a third of it
is due to RL training. In-domain, the comparison is not decisive: at 7B the difference changes sign
across shuffle seeds and between the two versions of the paper, and even averaged over ten seeds
its confidence interval spans zero; at 3B and 14B, SFT is slightly ahead under every seed. On
TEMPO and on RECOR's new domains, Rank-R1 shows no advantage over SFT; its advantage is confined to
RECOR's BRIGHT-derived domains, where the SFT model falls below BM25 and often falls back to the
first-shown document. We release our client, configurations, run files, and the logs of all 180k
LLM calls.

\section{Related Work}
\paragraph{LLM rerankers.} Zero-shot LLM rerankers compare documents pointwise, pairwise,
listwise, as in RankGPT~\cite{sun2023rankgpt}, or setwise~\cite{zhuang2024setwise}; distillation
from GPT-4 produced strong open listwise models such as RankZephyr~\cite{pradeep2023rankzephyr}.
Their effectiveness depends on the wording of the prompt~\cite{sun2025prompt} and on the order
in which candidates are presented, a symptom of the positional biases of LLMs over long
inputs~\cite{liu2024lost,tang2024permutation}.

\paragraph{Reasoning rerankers.} Following the success of reinforcement learning with verifiable
rewards for reasoning~\cite{shao2024deepseekmath}, several rerankers reason before judging
relevance. JudgeRank prompts an LLM to analyse the query and each document before a
judgement~\cite{niu2024judgerank}; Rank1~\cite{weller2025rank1} and
Rank-K~\cite{yang2025rankk} distil the reasoning of large reasoning models into pointwise and
listwise rerankers; Rank-R1 trains Setwise rerankers with GRPO~\cite{zhuang2025rankr1};
REARANK trains a listwise reasoning agent with RL from only 179 annotated
queries~\cite{zhang2025rearank}; and ReasonRank combines synthesised reasoning-intensive training
data with cold-start SFT and RL~\cite{liu2025reasonrank}. Their main out-of-domain test bed is
BRIGHT~\cite{su2025bright}. Whether the reasoning itself helps is contested: for pointwise
rerankers trained under identical conditions, a reranker without reasoning was found to be more
effective, and disabling the reasoning of a reasoning reranker improved it~\cite{jedidi2025overthink}.

\paragraph{Reproducibility.} Two studies reproduced Setwise reranking itself, examining its
efficiency--effectiveness trade-offs, comparison window size, and document
truncation~\cite{lawrie2025setwise,podolak2025setwise}; others provided reproducible BRIGHT
baselines~\cite{sharifymoghaddam2026bright} and reproduced adaptive reranking on
BRIGHT~\cite{rathee2026gar}. None of them reproduces an RL-trained reasoning reranker. A separate
concern for all LLM-based methods is that greedy decoding is not bitwise reproducible when the
composition of the batch changes~\cite{nondeterminism2025,he2025nondeterminism}, which we quantify
for Rank-R1. TEMPO~\cite{abdallah2026tempo} and RECOR~\cite{ali2026recor} were released after
Rank-R1 and add temporal and conversational reasoning requirements, respectively.

\section{The Original Study}
\paragraph{Setwise reranking.} Given a query and the BM25 top-100, Setwise~\cite{zhuang2024setwise}
asks an LLM which of $c{+}1$ documents (here 20) is most relevant, and uses the answers as the
comparison function of a heap sort that extracts the top-$k$ ($k{=}10$). Before every comparison
the documents are shuffled and labelled \texttt{[1]}--\texttt{[20]}; an unparseable answer keeps
the current heap order.

\paragraph{Rank-R1.} Rank-R1 adds a reasoning instruction (\texttt{<think>}\ldots\texttt{</think>}
followed by \texttt{<answer>[i]</answer>}) and trains LoRA adapters~\cite{hu2022lora} on the 3B,
7B, and 14B Qwen2.5-Instruct models with GRPO, rewarding only a correct answer in the required
format, on roughly 18\% of
the MS~MARCO training queries distributed with Tevatron~\cite{gao2023tevatron}. The baseline is the
same Setwise prompt without reasoning, fine-tuned with SFT on all training queries; the original
study itself notes that SFT catches up with GRPO once it has seen 5--7\% of the data. Four
conditions per model size are compared: Setwise zero-shot, Rank-R1 prompt zero-shot, Setwise SFT,
and Rank-R1 GRPO. All rerank the BM25 top-100; DL uses queries truncated to 32 tokens and passages
to 512 tokens, BRIGHT 1024 and 1024. Decoding is greedy with vLLM.

\section{Reproduction Setup}
\paragraph{Artefacts.} We use the authors' repository at its paper-era commit
(\texttt{a5ee1a9}, March 2025) and its current head (\texttt{bf7911d}), the six released LoRA
adapters (\texttt{ielabgroup/Rank-R1-\{3,7,14\}B-v0.1}, \texttt{Setwise-SFT-\{3,7,14\}B-v0.1}), and
the Qwen2.5-Instruct base models, all pinned to Hugging Face revisions listed in our artefact.
BRIGHT is read from a pinned revision of the official dataset; DL uses the
Pyserini~\cite{lin2021pyserini} prebuilt MS~MARCO passage index.

\paragraph{Hardware and software.} One NVIDIA RTX~4090 (24\,GB), vLLM~0.11~\cite{kwon2023vllm}
serving the base model with both adapters through its OpenAI-compatible API (in WSL2), and
Pyserini~2.4.0 with JDK~21 for the first stage. The 14B models are served with FP8 weights and an
FP8 KV cache to fit in memory; all other models run in bf16 as in the original.

\paragraph{Faithfulness of the reranking code.} Our client copies the heap sort, parsing, and voting
logic verbatim and reproduces the paper-era prompt format exactly. It differs in three documented
ways (Table~\ref{tab:deviations}): (i) several queries are reranked concurrently so that the server
batches requests, whereas the original sends one request at a time; (ii) the in-comparison shuffle
uses a separate random generator per query, seeded from (seed, query id), rather than one global
stream, so that results do not depend on processing order; and (iii) neutral sampling parameters
are sent explicitly (Section~\ref{sec:variance}). DL20 is reranked only for its 54 judged topics,
which does not change any score.

\paragraph{Statistics.} We compare systems with two-sided paired randomisation (sign-flip)
tests~\cite{smucker2007significance} with 20,000 permutations and give 95\% bootstrap confidence
intervals (CIs) over queries. Where we report macro averages over tasks or domains, both are
stratified by task or domain; on RECOR, the turns of a conversation are resampled together. We
report $p$-values without correction for multiple comparisons~\cite{carterette2012multiple} and
note where this matters.

\begin{table}[t]
\caption{Differences between the original setup and ours. All other settings (prompts, heap
sort with 19 children and $k{=}10$, BM25 top-100, truncation lengths, greedy decoding,
2048-token generation limit of the paper-era code) follow the original.}
\label{tab:deviations}
\centering\scriptsize
\begin{tabular}{>{\raggedright\arraybackslash}p{2.2cm}>{\raggedright\arraybackslash}p{4.3cm}>{\raggedright\arraybackslash}p{4.9cm}}
\toprule
Aspect & Original (paper / released code) & Ours \\
\midrule
Hardware & H100 GPUs (training); inference GPU not reported & one RTX~4090 (24\,GB), WSL2 \\
Inference engine & vLLM offline \texttt{LLM.chat} (version not stated), one request at a time & vLLM~0.11 OpenAI server (V1 engine: prefix caching and chunked prefill on); up to 54 queries concurrently \\
14B precision & bf16 & FP8 weights and FP8 KV cache \\
Shuffle RNG & one global stream, seed 929 & one stream per query, seeded by hash(seed, query id); seed 929 and seeds 1--9, so our shuffles differ from the original's \\
Sampling defaults & SamplingParams (no repetition penalty) & same, sent explicitly; server started with \texttt{-{}-generation-config vllm} \\
DL20 topics & all 200 reranked, 54 judged scored & 54 judged reranked and scored \\
Scoring & \texttt{trec\_eval -c} via Pyserini & pytrec\_eval with the same semantics \\
\bottomrule
\end{tabular}
\end{table}

Our artefacts (code, environment lock, configurations, run files, and the logs of every
comparison) will be archived with a DOI.

\section{RQ1: Reproducing the Reported Effectiveness}\label{sec:rq1}
\begin{table}[t]
\caption{nDCG@10 on TREC DL19/DL20: values reported in the arXiv~\cite{zhuang2025rankr1arxiv} and
SIGIR~\cite{zhuang2025rankr1} versions of the original paper, our reproduction with seed 929
(Ours), and mean $\pm$ standard deviation over shuffle seeds (number of seeds in parentheses).}
\label{tab:dl}
\centering\scriptsize\setlength{\tabcolsep}{2.5pt}
\resizebox{\textwidth}{!}{\begin{tabular}{llcccccccc}
\toprule
 & & \multicolumn{4}{c}{DL19} & \multicolumn{4}{c}{DL20} \\
\cmidrule(lr){3-6}\cmidrule(lr){7-10}
Size & Model (training) & arXiv & SIGIR & Ours & Seeds & arXiv & SIGIR & Ours & Seeds \\
\midrule
3B & Setwise (zero-shot) & .371 & .453 & .384 & -- & .317 & .342 & .291 & -- \\
3B & Rank-R1 prompt (zero-shot) & .605 & .570 & .600 & -- & .538 & .546 & .542 & -- \\
3B & Setwise (SFT) & .734 & .738 & .733 & .728$\pm$.004 (3) & .672 & .684 & .685 & .685$\pm$$<$.001 (3) \\
3B & Rank-R1 (GRPO) & .713 & .693 & .710 & .712$\pm$.005 (3) & .668 & .647 & .655 & .661$\pm$.005 (3) \\
\midrule
7B & Setwise (zero-shot) & .675 & .683 & .656 & -- & .636 & .630 & .621 & -- \\
7B & Rank-R1 prompt (zero-shot) & .712 & .694 & .703 & -- & .662 & .654 & .658 & -- \\
7B & Setwise (SFT) & .738 & .733 & .742 & .742$\pm$.003 (10) & .692 & .682 & .678 & .685$\pm$.004 (10) \\
7B & Rank-R1 (GRPO) & .727 & .739 & .735 & .730$\pm$.005 (10) & .685 & .691 & .701 & .687$\pm$.010 (10) \\
\midrule
14B & Setwise (zero-shot) & .677 & .698 & .687 & -- & .648 & .657 & .652 & -- \\
14B & Rank-R1 prompt (zero-shot) & .679 & .678 & .684 & -- & .652 & .658 & .682 & -- \\
14B & Setwise (SFT) & .729 & .735 & .734 & .736$\pm$.003 (5) & .689 & .704 & .717 & .705$\pm$.010 (5) \\
14B & Rank-R1 (GRPO) & .714 & .719 & .724 & .722$\pm$.007 (5) & .691 & .692 & .691 & .693$\pm$.006 (5) \\
\bottomrule
\end{tabular}}
\end{table}
\paragraph{TREC DL.} The original study exists in two versions: the arXiv preprint (v1, March
2025)~\cite{zhuang2025rankr1arxiv} and the SIGIR 2026 paper~\cite{zhuang2025rankr1}. Their BRIGHT
results are identical, but all 24 Setwise and Rank-R1 DL values differ in the SIGIR version (the
BM25, RankZephyr, and RankGPT baselines are unchanged), by up to .082 (3B zero-shot Setwise on
DL19; mean absolute change .014); the SIGIR version does not state the reason.
Table~\ref{tab:dl} compares our runs with both. Our numbers differ from the arXiv values
by .011 on average (maximum .030; 12 cells within .01 and 21 within .02) and from the SIGIR values
by .014 (maximum .069; 15 within .01 and 19 within .02), i.e.\ by no more than the two original
reports differ from each other. The largest differences from the arXiv values involve the 3B
zero-shot Setwise model,
whose answers are unparseable in most comparisons (Section~\ref{sec:rq4}) and whose two
reported DL19 values are themselves .082 apart, and two 14B cells on DL20 that we obtain higher
than either report (Rank-R1 prompt zero-shot, Setwise SFT), which may reflect our FP8
deployment or shuffle randomness (Section~\ref{sec:variance}). The first claim reproduces in the
sense that GRPO-trained Rank-R1 stays within .03 of Setwise SFT in-domain under every seed; whether
the two are on par, or which is better, these test sets cannot decide (Section~\ref{sec:variance}).

\paragraph{BRIGHT.} Table~\ref{tab:bright} reports the 14B models on the twelve BRIGHT tasks, the
setting in which the original study observes the largest benefit of reasoning. Our per-task
nDCG@10 is within .02 of the reported value for 22 of the 24 cells (mean absolute difference
.008 for Rank-R1 and .011 for Setwise SFT); the two exceptions are Rank-R1 on psychology
($+$.028) and robotics ($-$.024). The averages are .203 for Rank-R1 (reported .205) and .163 for
Setwise SFT (reported .167), so the gap of $+$.040 (95\% CI [.030, .051], $p<.001$) matches the
reported $+$.038. Rank-R1 is ahead on 10 of the 12 tasks (the exceptions are LeetCode, $-$.001,
and TheoremQA questions, $-$.003). The core of the second claim, that the GRPO-trained 14B model
is a clearly better reranker than the SFT model on reasoning-intensive queries, therefore
reproduces with a single consumer GPU and FP8 inference.

\begin{table}[t]
\caption{nDCG@10 on BRIGHT (14B models, BM25 top-100, seed 929): our reproduction (Ours) and the
values reported in the original paper (Orig.; identical in the arXiv and SIGIR versions).}
\label{tab:bright}
\centering\scriptsize
\begin{tabular}{lccccc}
\toprule
 & & \multicolumn{2}{c}{14B Setwise (SFT)} & \multicolumn{2}{c}{14B Rank-R1 (GRPO)} \\
\cmidrule(lr){3-4}\cmidrule(lr){5-6}
Task & BM25 & Ours & Orig. & Ours & Orig. \\
\midrule
Biology & .182 & .206 & .220 & .308 & .312 \\
Earth science & .279 & .281 & .293 & .374 & .385 \\
Economics & .164 & .170 & .154 & .217 & .212 \\
Psychology & .134 & .214 & .230 & .292 & .264 \\
Robotics & .109 & .184 & .201 & .202 & .226 \\
StackOverflow & .163 & .172 & .157 & .182 & .189 \\
Sustainable living & .161 & .210 & .203 & .266 & .275 \\
Pony & .043 & .050 & .062 & .093 & .092 \\
LeetCode & .247 & .197 & .194 & .195 & .202 \\
AoPS & .065 & .082 & .095 & .094 & .097 \\
TheoremQA theorems & .021 & .095 & .099 & .121 & .119 \\
TheoremQA questions & .073 & .097 & .097 & .094 & .092 \\
\midrule
Average & .137 & .163 & .167 & .203 & .205 \\
\bottomrule
\end{tabular}
\end{table}

\paragraph{What the BRIGHT gap measures.} C2 attributes this advantage to reasoning learned with RL.
The original's own BRIGHT results, of which we reran only the 14B GRPO and SFT models, suggest a
more mixed picture: at 14B, SFT lowers Setwise from .180 (zero-shot) to .167, the reasoning prompt
alone raises zero-shot effectiveness from .180 to .193, and GRPO training adds .012 on top. Only
about a third of the reported .038 gap thus comes from RL training; the rest reflects the reasoning
prompt and the out-of-domain degradation of SFT, which the original study also notes. At 3B and
7B, the reported GRPO$-$SFT gaps are $+$.007 and $-$.003, so the advantage is specific to the size
we reran. The comparison with the GPT-4-based reranker (.170) rests on a number that the original
study copied from a run with a different BM25 implementation.

\section{RQ2: Sources of Variation}\label{sec:variance}
\paragraph{First stage.} With Pyserini~2.4.0, running \texttt{-{}-bm25} without explicit parameters on
the prebuilt MS~MARCO passage index silently switches to the tuned parameters
($k_1{=}0.82$, $b{=}0.68$), yielding nDCG@10 of .497/.488 on DL19/DL20 instead of the .506/.480 of
the run with the standard Anserini parameters ($k_1{=}0.9$, $b{=}0.4$) that the original study
reranks, even though the repository names the run file \texttt{bm25-default}. Specifying the
parameters reproduces the original first stage exactly; the BRIGHT first stage reproduces exactly
on all twelve tasks (average .137). We did not rerank the alternative first stage, so its effect on
the final ranking is not measured.

\paragraph{Code revisions.} The repository changed after the arXiv version: commit
\texttt{b36517b} (May 2025) introduced ``v0.2'' models. For the released v0.1 checkpoints, the
current code
differs from the paper-era code in two ways that can affect results: documents are rendered as
\texttt{[i]: text} with a configurable separator instead of \texttt{[i] text} (the format used
to build the GRPO and SFT training data), and the generation limit is 8000 instead of 2048
tokens. In addition, the README command for the Setwise-SFT baseline fails with the current
code because its prompt file lacks the two fields the new formatting code requires.
For the released 7B Rank-R1 model, the current format and limit give .728/.697 on DL19/DL20
instead of .735/.701 with the paper-era code (seed 929), values within the range that the shuffle
seed alone produces for this model (DL19 \mbox{.722--.737}, DL20 \mbox{.672--.701}). The SIGIR version
links to the main branch of the repository but does not say which revision produced its updated
DL numbers; the current code does not bring our runs closer to them (closer on DL20, farther on
DL19).

\paragraph{Inference-server defaults.} The original code calls vLLM offline with explicit
\texttt{SamplingParams} (greedy, no repetition penalty). The OpenAI-compatible server of vLLM~0.11,
which is the natural way to serve several adapters to a concurrent client, instead applies the
sampling defaults from the model's generation configuration
(\texttt{generation\_\allowbreak{}config.\allowbreak{}json}) unless told otherwise; for
Qwen2.5-Instruct these include a repetition penalty of 1.05. A reproduction that only switches
to the server therefore silently changes decoding. We disable these defaults
(Table~\ref{tab:deviations}) and measured what they would have changed: with the penalty,
Rank-R1 (GRPO) scores .714/.660 at 3B and .726/.696 at 7B on DL19/DL20, instead of .710/.655 and
.735/.701, i.e.\ changes of at most .009, comparable to the differences between shuffle seeds.
Batching matters at a similar scale: reranking the DL19 queries one at a time, as the original
code does, gives .741 instead of .735 for the 7B GRPO model with the same seed. The shuffles are
identical in both runs, so we attribute the difference to floating-point results that depend on
the composition of the batch~\cite{nondeterminism2025,he2025nondeterminism}.

\begin{figure}[t]
\centering
\includegraphics[width=\textwidth]{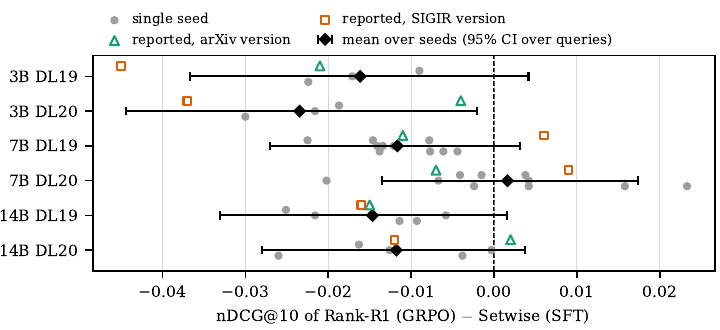}
\caption{GRPO$-$SFT difference in nDCG@10 on TREC DL. Grey: single shuffle seeds (3, 10, and 5 seeds
for 3B, 7B, and 14B). Black: each query's score averaged over the seeds, with a 95\% bootstrap CI
over queries. Open markers: the differences reported in the two versions of the original paper.}
\label{fig:seeds}
\end{figure}

\paragraph{Shuffle seed and run-to-run noise.} The documents in each comparison are shuffled, so a
single run measures one draw of this randomness. The original code seeds one global stream with
929; our client derives a separate stream per query, so our seed 929 does not reproduce the
original shuffles and has no special status. We first ran three seeds per model size; after the
7B results showed a seed-dependent sign, we extended 7B to ten seeds and 14B to five, and repeated
the 7B GRPO run twice with seed 929. Single runs differ by up to .03 between seeds
(Table~\ref{tab:dl}), more for GRPO than for SFT in five of the six settings (7B DL20: standard
deviation .010 vs .004).
At 7B on DL20, the GRPO$-$SFT difference ranges from $-$.020 to $+$.023 across the ten seeds, is
positive for five and negative for five, and is nominally significant for one seed only
($p=.036$, favouring GRPO; seed 929). Even this run does not repeat: with the same seed, two further
runs give .690 and .694 instead of .701, and 43 of the 54 queries change score. These repeats
differ only in how the server batched the requests; the original code sends one request at a time,
so this part of the variation is specific to batched serving, whereas the shuffle seed matters in
both setups. In all other settings SFT is ahead under every seed (3B and 14B on both datasets, 7B
on DL19), but significantly so for at most one seed per setting.

Averaging each query's score over the seeds removes most of the shuffle noise but not the sampling
of queries (Fig.~\ref{fig:seeds}): the seed-averaged difference is $+$.002 at 7B on DL20 (95\% CI
[$-$.013, .017]) and $-$.012 on DL19 ([$-$.027, .003]); over all six settings it lies between
$-$.023 and $+$.002, and its CI includes zero in five of them. With 43 and 54 queries, the test
sets cannot resolve differences of .01--.02~\cite{sakai2016power}: SFT is consistently, if
slightly, ahead at 3B and 14B, but significantly so only at 3B on DL20 ($p=.037$, not after
correction for the six settings), and at 7B the difference is indistinguishable from zero. Parity
in the sense of C1 can therefore be neither confirmed nor rejected with these test sets. The two
versions of the original
paper report 7B differences of $-$.011/$-$.007 (arXiv) and $+$.006/$+$.009 (SIGIR) on DL19/DL20,
of the same size as the variation between our seeds, and the SIGIR text describes GRPO as less
effective than SFT ``except for the 7B backbone''~\cite{zhuang2025rankr1}. Our runs do not support
such an exception: at 7B, SFT is ahead under every seed on DL19, and the sign varies on DL20. A
single run, and a significance test computed on it, is therefore not sufficient to order two
rerankers whose effectiveness differs by about .01--.02.

\section{RQ3: Generalisation to Temporal and Conversational Reasoning}\label{sec:rq3}
We use the RETECO~v1.1 release of TEMPO and RECOR (development split), rerank the official BM25
top-100 (TEMPO: the question with HTML removed; RECOR: the current turn followed by the
conversation history, the stronger of the two official first-stage queries), and keep the BRIGHT
settings (1024-token queries and passages). To bound the cost on one GPU, we rerank a fixed random
sample of at most 40 queries per domain (seed 2027): 309 of the 519 TEMPO queries (13 domains)
and 438 of the 858 RECOR turns (11 domains). On these samples BM25 scores .116 and .432
(domain-macro nDCG@10, the official RETECO aggregation), close to its .115 and .438 on the full
development sets. We use the 14B models with seed 929.

Six of RECOR's eleven domains were built by turning BRIGHT questions into conversations (biology,
earth science, economics, psychology, robotics, sustainable living); their conversations are marked
as derived from BRIGHT in the release~\cite{ali2026recor}, and the other five domains come from
other StackExchange sites. Because BRIGHT is where the original study observed the advantage of
GRPO, we report RECOR both as a whole and for these two groups separately (Table~\ref{tab:gen}).
This split was not planned before the first results; it follows the provenance documented by
RECOR's authors.

\begin{table}[t]
\caption{TEMPO and RECOR (14B, seed 929, at most 40 queries per domain): BM25 recall@100 and
nDCG@10 (domain macro-averages), and the GRPO$-$SFT difference with its 95\% CI and $p$-value.
RECOR is also split into the domains derived from BRIGHT and the new ones; for RECOR, the number
of conversations is given in parentheses.}
\label{tab:gen}
\centering\scriptsize\setlength{\tabcolsep}{2.6pt}
\begin{tabular}{lrrcccccc}
\toprule
 & & & BM25 & \multicolumn{3}{c}{nDCG@10} & \multicolumn{2}{c}{GRPO$-$SFT} \\
\cmidrule(lr){5-7}\cmidrule(lr){8-9}
Data & Dom. & Queries & R@100 & BM25 & SFT & GRPO & diff.\ [95\% CI] & $p$ \\
\midrule
TEMPO & 13 & 309 & .407 & .116 & .284 & .279 & $-$.005 [$-$.037, .028] & .80 \\
RECOR (all) & 11 & 438 (188) & .827 & .432 & .442 & .494 & $+$.051 [.025, .078] & $<$.001 \\
\quad from BRIGHT & 6 & 240 (122) & .879 & .534 & .447 & .544 & $+$.098 [.059, .137] & $<$.001 \\
\quad new & 5 & 198 (66) & .764 & .309 & .437 & .433 & $-$.004 [$-$.040, .031] & .82 \\
\bottomrule
\end{tabular}
\end{table}

On TEMPO, both rerankers more than double the effectiveness of BM25 ($p<.001$), but Rank-R1 is
not better than Setwise SFT ($-$.005, 95\% CI [$-$.037, .028]; ahead in 4 of the 13 domains).
BM25's recall@100 on TEMPO is only .407, which bounds both rerankers.
On RECOR as a whole, Rank-R1 improves on SFT by .051 ([.025, .078], $p<.001$), as on BRIGHT. The
split shows where this comes from. In the five new domains, Rank-R1 shows no advantage ($-$.004, [$-$.040, .031],
$p=.82$; the CI excludes a gain of the size seen on BRIGHT), and both rerankers improve on BM25
by .12--.13 ($p<.001$). In the six
BRIGHT-derived domains, Rank-R1 merely matches BM25 ($+$.010, $p=.72$), and Setwise SFT falls
below it ($-$.087, $p=.004$). On RECOR, the advantage of GRPO training is therefore an advantage on
BRIGHT-derived content, where the SFT model degrades, rather than on conversational queries as
such; on TEMPO and on RECOR's new domains, we find no difference between the two training
regimes. With one
seed and at most 40 queries per domain, these conclusions concern differences of a few points,
and the two domain groups also differ in other respects (e.g.\ BM25 is much stronger on the
BRIGHT-derived domains), so the split shows where the advantage occurs, not why.

\section{RQ4: The Cost of Reasoning}\label{sec:rq4}
We analyse the per-comparison logs of the 14B models (seed 929; Table~\ref{tab:behaviour}).
Because the reranking code shuffles the documents before every comparison, the label a model
answers carries no information about relevance; a model that ignores positions answers
\texttt{[1]} as often as \texttt{[2]}, whatever the size of the window. We also replay each
query's logged answers through the same heap sort with the same per-query shuffles, which
reproduces all saved rankings exactly and tells us, for each answer, which document was chosen and
whether it is relevant.

\begin{table}[t]
\caption{Behaviour of the 14B rerankers (seed 929). nDCG@10 averaged over datasets, tasks, or
domains; generated tokens per query; share of comparisons cut by the 2048-token limit; ratio of
answers \texttt{[1]} to \texttt{[2]} over all comparisons (1 = no position preference). The lower
part uses the comparisons whose window contains at least one relevant document: share answered
\texttt{[1]}; share in which the first-shown document is relevant (the precision of a model that
always answers \texttt{[1]}); and share whose chosen document is relevant, overall, after an
answer \texttt{[1]}, and after any other answer.}
\label{tab:behaviour}
\centering\scriptsize\setlength{\tabcolsep}{3.2pt}
\begin{tabular}{lrrrrrrrr}
\toprule
 & \multicolumn{2}{c}{TREC DL} & \multicolumn{2}{c}{BRIGHT} & \multicolumn{2}{c}{TEMPO} & \multicolumn{2}{c}{RECOR} \\
\cmidrule(lr){2-3}\cmidrule(lr){4-5}\cmidrule(lr){6-7}\cmidrule(lr){8-9}
 & GRPO & SFT & GRPO & SFT & GRPO & SFT & GRPO & SFT \\
\midrule
nDCG@10 & .708 & .725 & .203 & .163 & .279 & .284 & .494 & .442 \\
Generated tokens / query & 2,845 & 183 & 3,733 & 155 & 3,997 & 176 & 3,028 & 165 \\
Cut at 2,048 tokens (\%) & 0.2 & 0.0 & 1.6 & 0.0 & 0.7 & 0.0 & 0.5 & 0.0 \\
Answers \texttt{[1]} / answers \texttt{[2]} & 0.9 & 1.7 & 1.0 & 10.8 & 0.7 & 3.3 & 0.8 & 4.5 \\
\midrule
\multicolumn{9}{l}{\emph{Windows that contain a relevant document}} \\
Answered \texttt{[1]} (\%) & 10.3 & 5.7 & 8.2 & 29.6 & 5.3 & 6.9 & 11.2 & 25.7 \\
First shown is relevant (\%) & 36.8 & 37.7 & 8.3 & 8.2 & 4.8 & 6.3 & 6.9 & 7.5 \\
Chosen is relevant (\%) & 82.3 & 85.2 & 33.9 & 26.0 & 47.4 & 48.3 & 41.2 & 36.8 \\
\quad after \texttt{[1]} (\%) & 85.1 & 87.8 & 32.1 & 13.9 & 36.7 & 34.4 & 31.4 & 15.8 \\
\quad after another label (\%) & 82.1 & 85.0 & 34.7 & 31.3 & 48.2 & 49.3 & 42.7 & 44.2 \\
\bottomrule
\end{tabular}
\end{table}

\paragraph{Tokens and time.} Both models rerank the same candidates with the same truncation, so
they process similar numbers of prompt tokens (about 40k per query on DL, 140--150k on BRIGHT
and RECOR, and 340k on TEMPO, whose documents mostly reach the 1024-token limit). Rank-R1
generates 2.8k--4.0k tokens per query, 16--24 times as many as Setwise SFT, which answers with a
single label.
On DL, where both models ran back to back on the same server, Rank-R1 took twice as long (18 vs.\
9 minutes for DL19 and DL20); on BRIGHT the two runs took about 28 and 13 hours on our GPU. Between
0.2\% and 1.6\% of Rank-R1's comparisons hit the 2048-token generation limit of the paper-era code,
all of them in a loop that repeats the same text, and all of its unparseable answers are such
truncated outputs; an unparseable answer keeps the current heap order. The zero-shot prompts are
less robust: the 3B Setwise model gives no parseable answer in 60\% (DL19) and 71\% (DL20) of its
comparisons, which explains why this cell is the hardest to reproduce (Section~\ref{sec:rq1}).

\paragraph{Position bias.} On DL, the models show at most a mild preference for a position
(\texttt{[1]}/\texttt{[2]} ratio 1.7 for SFT). On the reasoning-intensive data, Setwise SFT
answers \texttt{[1]}, the first document shown, 3 to 11 times as often as \texttt{[2]}; on
individual BRIGHT tasks the ratio reaches 39 (StackOverflow) and 61 (LeetCode). Rank-R1 stays
close to uniform in aggregate (ratios 0.7--1.0), although individual tasks and domains range from
0.3 to 3.7.
When a window contains a relevant document, SFT answers \texttt{[1]} in 30\% of the cases on
BRIGHT and 26\% on RECOR. These answers pick a relevant document 14\% and 16\% of the time, closer
to the 8.2\% and 7.5\% of windows whose first-shown document is relevant than to the 31\% and 44\%
of its other answers. On TEMPO, SFT rarely answers this way (7\%). Per comparison, Rank-R1 selects
a relevant document more often than SFT on BRIGHT (34\% vs.\ 26\%) and RECOR (41\% vs.\ 37\%),
whereas SFT is slightly more accurate on DL (85\% vs.\ 82\%) and TEMPO (48\% vs.\ 47\%), the same
ordering as nDCG@10. Had SFT's first-position answers been as accurate as its other answers, its
accuracy would have been 31\% on BRIGHT and 44\% on RECOR, an optimistic counterfactual because the
model likely falls back on the windows it finds hardest.

The fallback, however, is not a uniform explanation. Within RECOR it tracks the advantage:
SFT answers \texttt{[1]} in 40\% of all comparisons in the BRIGHT-derived domains and in 19\% in
the new ones, and across RECOR's domains Rank-R1's gain grows with SFT's preference (Spearman
$\rho=.76$ for the share of \texttt{[1]} answers, permutation $p=.01$; $\rho=.51$ for the ratio,
$p=.11$). Within BRIGHT, the relation is reversed ($\rho=-.85$ for the ratio, $p<.001$;
$\rho=-.41$ for the share, $p=.19$): the tasks with the strongest preference (LeetCode,
StackOverflow, TheoremQA, and AoPS; ratios of 18--61) show some of the smallest gains for
Rank-R1 ($-$.003 to $+$.026), presumably because both models remain weak there (nDCG@10 below
.20), while the largest gains occur on biology and earth science ($+$.103 and $+$.094, ratios 4.1
and 6.5). Across all 36 tasks and domains, the association also depends on the measure
($\rho=.30$ for the ratio, $p=.08$; $\rho=.56$ for the share, $p<.001$). We therefore read the
first-position fallback as a symptom of the SFT model failing on BRIGHT-style inputs, not as a
full account of the gap.

\section{Discussion and Conclusions}
\paragraph{Summary.} A single 24\,GB GPU replicates Rank-R1's effectiveness on TREC DL and BRIGHT
with the released checkpoints and the paper-era code (RQ1). At 14B, GRPO training improves BRIGHT
nDCG@10 over SFT by .040, although by the original's own numbers only about a third of the gap is
due to RL training. In-domain, the sign of the GRPO$-$SFT difference at 7B depends on the shuffle
seed and on the version of the paper, and with 43 and 54 queries even seed-averaged differences of
.01--.02 remain unresolved (RQ2). On data released after the original study, Rank-R1 shows no
advantage over SFT except in RECOR's BRIGHT-derived domains, where SFT falls below BM25 (RQ3). Reasoning costs
16--24 times as many generated tokens; SFT's first-position fallback accompanies its failures on
BRIGHT-style data but does not explain the gap task by task (RQ4). To the question in our title we
therefore answer: not in general. The released GRPO model avoids a failure of the SFT model on
BRIGHT and BRIGHT-derived data, but shows no advantage on the new domains we tested.

\paragraph{Recommendations and lessons.} (1) Report LLM reranker comparisons over several shuffle
seeds and with confidence intervals over queries; on DL19/DL20, differences of .01--.02 cannot be
resolved even then. (2) State first-stage parameters explicitly rather than relying on library
defaults, and pin sampling settings when moving from offline inference to an inference server.
(3) Release, with each checkpoint, the exact code revision and commands that produced the reported
numbers, and keep the README commands working; when results change between versions of a paper,
say why. (4) Evaluate reasoning rerankers beyond BRIGHT and its derivatives, and include the
zero-shot reasoning prompt as a control, so that gains from RL training can be separated from
failures of the supervised baseline. (5) Because Setwise shuffles the candidates, the distribution
of answer labels is a free diagnostic of positional fallback; report it alongside effectiveness.
Beyond the pitfalls above, the main practical obstacles were throughput, not correctness: the
long BRIGHT and TEMPO prompts allow only a few concurrent requests at 14B, so a single condition
took up to 28 hours on one GPU, and the server's throughput degraded after about a day of
uptime, so we restarted it between datasets.

\paragraph{Limitations.} We replicate inference with the released checkpoints, not training, so
the data-efficiency part of the first claim is taken as given, and our conclusions concern these
checkpoints rather than GRPO training in general. The 14B models, and with them all out-of-domain
results, run with FP8 weights and KV cache. We did not rerun the zero-shot rerankers or the
GPT-4-based baseline on BRIGHT, TEMPO, or RECOR, so the decomposition of the BRIGHT gap rests on the
reported numbers. BRIGHT, TEMPO, and RECOR are evaluated with a single seed, TEMPO and RECOR on a
fixed sample of at most 40 queries per domain of the development sets, and the RECOR split was
decided after seeing the overall results. All rerankers use BM25 candidates; the 32B extension in
the SIGIR version, which uses a stronger first stage and different training data, does not fit our
GPU and is out of scope.

\bibliographystyle{splncs04}
\bibliography{refs}
\end{document}